\documentclass[aps,prb,twocolumn,10pt,floatfix,nofootinbib]{revtex4-2}

\usepackage{amsmath,amssymb,amsbsy}
\usepackage{graphicx}
\usepackage{bm}
\usepackage{color}
\usepackage[colorlinks=true,citecolor=blue,linkcolor=blue,urlcolor=blue,anchorcolor=blue]{hyperref}
\usepackage{cleveref}
\hypersetup{colorlinks=true, linkcolor=blue, citecolor=blue, urlcolor=blue}

\begin{document}

\title{Inelastic Scattering Between Propagating and Domain-Wall-Bound Magnons in Altermagnets}

\author{Chuhan Liu}
\author{Zhaozhuo Zeng}
\author{Zhejunyu Jin}
\author{Jie Liu}
\author{Peng Yan}
\email[Contact author: ]{yan@uestc.edu.cn}
\affiliation{School of Physics and State Key Laboratory of Electronic Thin Films and Integrated Devices, University of Electronic Science and Technology of China, Chengdu 611731, China}

\begin{abstract}
Altermagnets host chiral-split magnons whose frequencies depend on the propagation direction, and their domain walls guide gapless bound magnons. How nonlinear scattering between propagating and wall-bound magnons selects the outgoing chirality in bilayer altermagnets remains unclear. Here, we theoretically study the three-magnon scattering between a normally incident bulk magnon and a magnon bound to a $180^\circ$ domain wall in a $d$-wave bilayer altermagnet. Conservation of energy and of the momentum along the wall confines the confluence (sum-frequency) and stimulated-splitting (difference-frequency) sidebands to a cut through the bulk bands at the wave number of the bound magnon. On this cut, the branch that is stiff along the wall normal, which is the right-handed branch for the wall studied here, spans a wide frequency band, whereas the other branch is open only in a narrow window inside it. A sideband can therefore be carried by a single chirality outside this window and by both chiralities inside it, with distinct outgoing wave vectors except at the branch crossing. Spin-dynamics simulations confirm the predicted wave vectors in the single-branch regime above the window, for both confluence and splitting, and in the two-branch regime for splitting, where a right-handed and a much weaker left-handed wave leave the wall at the same frequency. For a localized incident beam, the split waves with along-wall momentum opposite to that of the bound magnon emerge $67.6^\circ\pm 0.4^\circ$ apart at $0.310$ THz, close to the $67^\circ$ predicted by the bulk dispersion. We derive the cubic interaction at the wall and show that it allows both outgoing chiralities. The frequency windows originate from the altermagnetic band splitting and disappear for degenerate branches, which suggests a route to frequency-selective control of magnon chirality.
\end{abstract}

\maketitle

\section*{I. INTRODUCTION}

Altermagnets, an emerging class of magnetic phases, exhibit physical properties distinctly different from those of conventional ferromagnets and antiferromagnets, and have become an active research frontier in magnetism and spintronics~\cite{ref1,ref2,ref3,ref4,ref5}. These materials combine a compensated arrangement of magnetic moments in real space with spin-split electronic bands~\cite{ref6,ref7,ref8,ref9,ref10,ref11}. This combination gives rise to anomalous Hall and Nernst responses~\cite{ref12,ref13,ref14,ref15,ref16,ref17,ref18}, x-ray magnetic circular dichroism~\cite{ref19}, giant and tunneling magnetoresistance~\cite{ref20,ref21}, spin-current generation and spin-splitter torques~\cite{ref22,ref23,ref24,ref25}, and unconventional superconducting proximity effects~\cite{ref26,ref27,ref28,ref29,ref30}, while retaining the fast dynamics and the absence of stray fields known from antiferromagnets~\cite{ref31}. Altermagnets are therefore promising for spintronic and magnonic applications.

The same symmetry splits the magnon bands. In altermagnets, the frequency splitting between left- and right-handed magnons depends on their propagation direction even at zero field~\cite{ref32,ref33,ref34}. Inelastic neutron scattering has resolved this splitting in MnTe~\cite{ref34}. Measurements on MnF$_2$ found no resolvable splitting~\cite{ref35}. Because the two chiralities carry opposite spin, a chirality that can be selected by frequency and direction is an additional degree of freedom for magnonics. Beyond linear spin-wave theory, the band splitting opens chirality-selective channels for spontaneous magnon decay~\cite{ref36,ref37} and renormalizes the spectrum~\cite{ref38}, and the dipolar interaction couples magnons of opposite chirality where their branches cross~\cite{ref39}. Three-magnon interactions can also induce a chiral splitting by themselves, as shown for bilayer antiferromagnets with Dzyaloshinskii--Moriya interaction~\cite{ref40}.

These studies concern uniform altermagnets. A domain wall can guide a bound magnon along its length~\cite{ref41,ref42,ref43,ref44,ref45,ref46,ref47,ref48,ref49,ref50,ref51,ref52,ref53}. In antiferromagnets, walls exchange linear and spin angular momentum with incident magnons~\cite{ref54,ref55} and can act as polarizers and retarders~\cite{ref56}. In altermagnets, domains and walls have been imaged and controlled~\cite{ref57}, their textures have been analyzed theoretically~\cite{ref58}, and the magnons bound to a wall were predicted to be gapless and chirally split, with a splitting that depends on the alignment of the wall~\cite{ref59}. For a wall along a direction of maximal splitting, which is the case studied below, a continuum analysis finds additional gapped bound states and a finite, polarization-dependent reflection of bulk magnons~\cite{ref60}. These works concern the linear spectrum and linear scattering. Here we address the nonlinear coupling of the bound magnons to bulk magnons.

\begin{figure*}[t]
    \centering
    \includegraphics[width=178mm]{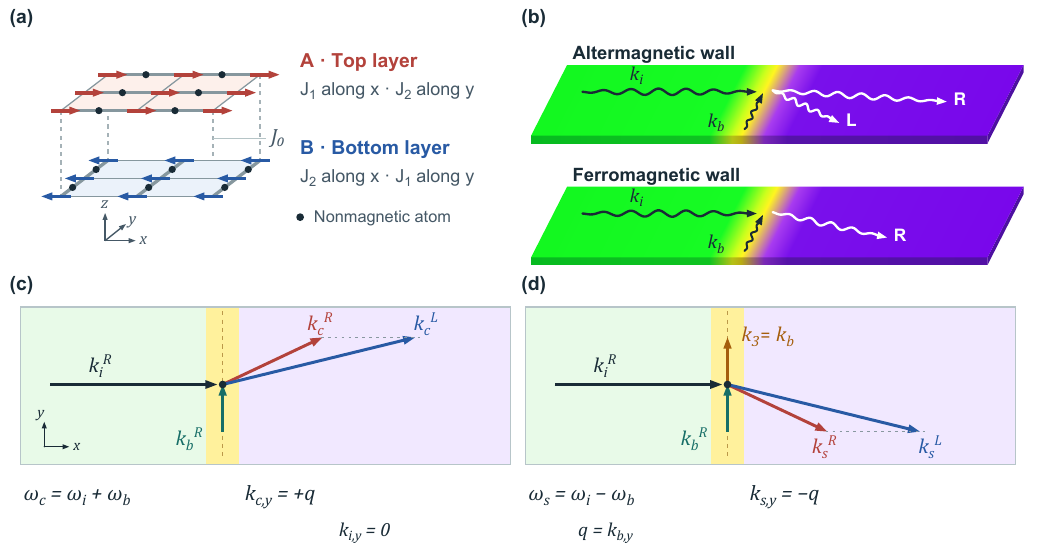}
    \caption{(a) Bilayer altermagnet with antiparallel moments in layers A (red) and B (blue). Thick and thin in-plane bonds denote $J_1$ and $J_2$, whose directions interchange between layers. Black dots denote nonmagnetic atoms.
    (b) Stimulated splitting at an altermagnetic wall (upper slab) and a ferromagnetic wall (lower slab). Green and purple denote oppositely magnetized domains, and yellow marks the wall. A right-handed incident bulk wave meets a populated right-handed bound wave propagating along the wall. White arrows show possible outgoing bulk waves. The altermagnetic wall can support either chirality when both branches are open. The arrows follow the group velocities: the right-handed wave then leaves close to the wall normal and the left-handed wave at a large angle to it (Sec.~\hyperref[sec:sims]{III}), whereas panels (c,d) show wave vectors. The ferromagnetic wall supports a right-handed wave. Arrow angles are schematic.
    (c,d) Wave vectors for confluence and stimulated splitting at normal incidence. Black and teal arrows denote the incident and bound waves, respectively. Red and blue arrows indicate alternative outgoing bulk modes at the same sideband frequency. The dotted guide joins their tips at the conserved along-wall wave number $+q$ in (c) and $-q$ in (d). The orange arrow in (d) marks the additional magnon created in the populated bound mode, $\mathbf{k}_3=\mathbf{k}_b$.}
    \label{fig:channels}
\end{figure*}
Three-magnon processes~\cite{ref61} are enhanced at magnetic textures. At a ferromagnetic wall or a narrow guiding channel, a propagating magnon and a bound magnon merge, or the propagating magnon splits under stimulation by the bound one, which produces sidebands at the sum and difference of the two frequencies~\cite{ref62,ref63}. Cascades of such processes at a texture generate magnonic frequency combs~\cite{ref64}. In altermagnets, the nonlinear scattering of propagating magnons by a skyrmion was found to depend strongly on the chirality of the incident magnon~\cite{ref65}. An incident bulk magnon can thus exchange energy and momentum along the wall with the guided mode. A ferromagnet has a single sense of precession, so the scattered bulk wave occupies a single right-handed branch [Fig.~\ref{fig:channels}(b)]. In a collinear antiferromagnet with degenerate chiral branches, bulk modes of opposite chirality share the same frequency at a given wave vector, so both are kinematically available at every sideband frequency. An altermagnet lies between these two limits. Its branches are split by an amount that depends on the direction, so the chirality available to a sideband should depend on the sideband frequency and on the momentum supplied by the bound magnon. It remains unclear which outgoing branches an incident magnon can excite through scattering from a bound mode that carries a definite momentum along a domain wall in a bilayer altermagnet.

In this work, we consider the interaction between a normally incident bulk magnon and a bound magnon propagating along the domain wall of a bilayer altermagnet. Their nonlinear scattering generates sidebands at the sum and difference of their frequencies. Conservation of energy and momentum along the wall fixes a cut through the bulk dispersion, on which the two chiral branches yield one or two outgoing wave vectors [Fig.~\ref{fig:channels}(c,d)]. On this cut one branch is open over a wide band and the other only in a narrow window inside it [Eq.~\eqref{eq:window}]. A sideband therefore has a single chirality outside the window and can have both inside it. We compare the predicted wave vectors with spatial Fourier spectra of the transmitted waves from spin-dynamics simulations, in the single-branch regime above the window and in the two-branch regime, including the branch crossing, where we separate the two chiralities by their polarization. We then localize the incident beam along the wall and compare the propagation directions of the two outgoing waves in real space with those predicted by their group velocities. We also derive the cubic interaction at the wall and show that it allows both outgoing chiralities. Its strength, and hence the conversion efficiency, is not evaluated here.

The paper is organized as follows. Section~\hyperref[sec:model]{II} introduces the model and the kinematic conditions. Section~\hyperref[sec:sims]{III} presents the simulations. Section~\hyperref[sec:discussion]{IV} discusses the scope of the results and concludes. The appendices give the equilibrium wall texture, the bound mode, the cubic interaction, and the polarization analysis.

\section*{II. MODEL}\label{sec:model}

The square-lattice bilayer in Fig.~\ref{fig:channels}(a) has an antiferromagnetic interlayer coupling $J_0>0$, ferromagnetic intralayer couplings $J_1,J_2>0$, and an easy axis along the $x$-direction. For spins of length $S$ at planar sites $\mathbf r$, the Hamiltonian is
\begin{equation}
\begin{aligned}
\mathcal H={}&J_0\sum_{\mathbf r}\mathbf S^A_{\mathbf r}\cdot\mathbf S^B_{\mathbf r}
 -K\sum_{\mathbf r,\ell}(S^\ell_{\mathbf r,x})^2\\
 &-\sum_{\mathbf r,\ell,\nu}J_{\ell\nu}\,
 \mathbf S^\ell_{\mathbf r}\cdot\mathbf S^\ell_{\mathbf r+a\hat{\nu}} .
\end{aligned}
\label{eq:hamiltonian}
\end{equation}
Here, $\ell=A,B$, $\nu=x,y$, $a$ is the lattice constant, and each in-plane bond appears once. The pairs $(J_{Ax},J_{Ay})=(J_1,J_2)$ and $(J_{Bx},J_{By})=(J_2,J_1)$ are interchanged by a $90^\circ$ lattice rotation, producing the $d$-wave splitting of the bulk magnons~\cite{ref2,ref39}.

For a uniform domain let $\mathbf e_1,\mathbf e_2$ be transverse unit vectors with $\mathbf e_1\times\mathbf e_2=\mathbf m_A^0=-\mathbf m_B^0$, where $\mathbf m_\ell=\mathbf S^\ell/S$. We introduce the circular components $\psi_{\ell,\sigma}(\mathbf r,t)=\delta\mathbf m_\ell\cdot(\mathbf e_1-i\sigma\mathbf e_2)\propto e^{i(\mathbf k\cdot\mathbf r-\omega t)}$ with frequency $\omega>0$ and wave vector $\mathbf k$. $\sigma=+1$ and $-1$ label the right- and left-handed modes, respectively. With this convention a right-handed mode precesses counterclockwise about $\mathbf m_A^0$, the local equilibrium direction of layer $A$, and has its larger amplitude on layer $A$, whereas a left-handed mode has its larger amplitude on layer $B$. Since $\mathbf m_A^0$ reverses across a $180^\circ$ wall, a mode of given $\sigma$ precesses in opposite senses about the laboratory $x$ axis in the two domains. For magnetic moment $M_sa^3$ per cell with the saturation magnetization $M_s$, the undamped Landau--Lifshitz equation reads $\dot{\mathbf m}_\ell=-\gamma\,\mathbf m_\ell\times\mathbf B_{\ell,\mathrm{eff}}$, where $\gamma$ is the gyromagnetic ratio and $\mathbf B_{\ell,\mathrm{eff}}=-(M_sa^3)^{-1}\partial\mathcal H/\partial\mathbf m_\ell$. Linearization gives
\begin{equation}
 i\partial_t
 \begin{pmatrix}\psi_{A,\sigma}\\ \psi_{B,\sigma}\end{pmatrix}
 =\sigma\Lambda
 \begin{pmatrix} d_A & J_0\\ -J_0 & -d_B\end{pmatrix}
 \begin{pmatrix}\psi_{A,\sigma}\\ \psi_{B,\sigma}\end{pmatrix},
 \label{eq:dynamics_matrix}
\end{equation}
where $\Lambda=\gamma S^2/(M_s a^3)$ and $d_\ell=J_0+2K+2\sum_\nu J_{\ell\nu}[1-\cos(k_\nu a)]$. The opposite signs of the two rows follow from the opposite equilibrium magnetizations. Defining $\bar d=(d_A+d_B)/2$ and $\delta d=(d_A-d_B)/2$, the positive-frequency root in each circular sector is
\begin{equation}
 \omega_\sigma(\mathbf k)=
 \Lambda\left(\sqrt{\bar d^{\,2}-J_0^2}+\sigma\delta d\right).
 \label{eq:disp_bulk}
\end{equation}
Under $k_x\leftrightarrow k_y$, $\bar d$ is unchanged and $\delta d$ reverses sign, so the two chiral dispersions interchange. At $\mathbf k=0$ they share the gap $\omega_\Gamma=2\Lambda\sqrt{K(J_0+K)}$.

\begin{figure}[t]
    \centering
    \includegraphics[width=\linewidth]{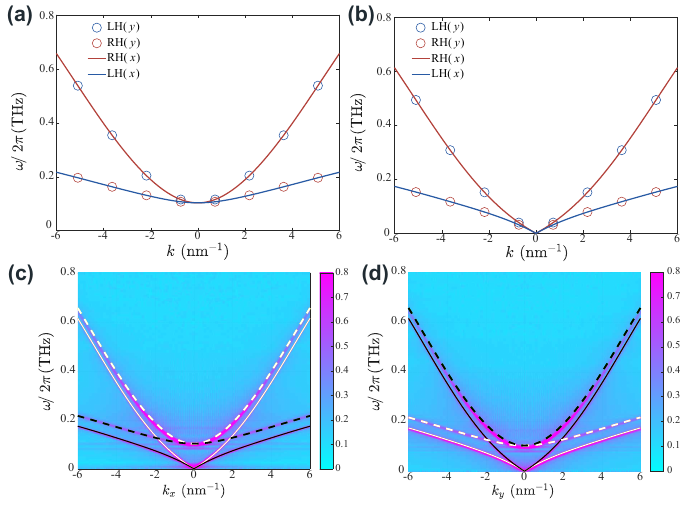}
    \caption{(a) Bulk dispersion along $x$ and $y$. (b) Bound-mode dispersion for walls oriented along these directions. The dispersions in (a) and (b) are calculated from Eqs.~\eqref{eq:disp_bulk} and \eqref{eq:disp_bound}, respectively. In (a,b), lines and circles denote propagation along $x$ and $y$, respectively. Red and blue denote right- and left-handed modes. (c,d) Simulated Fourier spectra along $x$ and $y$. White and black lines denote right- and left-handed branches. Dashed lines give Eq.~\eqref{eq:disp_bulk} and solid lines give Eq.~\eqref{eq:disp_bound}.}
    \label{fig:dispersion}
\end{figure}

The bulk gap sets the lower frequency limit for a propagating wave in the domains. A straight wall can also support a mode localized across the wall and propagating along it~\cite{ref59}. For $J_1=J_2$, a uniform displacement of the static wall costs no energy, giving a gapless bound branch in the continuum limit (Appendices~\hyperref[sec:app-A]{A} and~\hyperref[sec:app-B]{B}). Its long-wavelength dispersion motivates the lattice reference used in Fig.~\ref{fig:dispersion}(b),
\begin{equation}
 \omega_{b,\sigma}^{\mathrm{ref}}(q)=
 \left.\omega_\sigma(q\hat{\mathbf t})\right|_{K=0},
 \label{eq:disp_bound}
\end{equation}
where $\hat{\mathbf t}$ is the wall tangent and $q$ is the signed wave number along the wall. For $J_1\ne J_2$, Eq.~\eqref{eq:disp_bound} provides an estimate of $q$ at a given drive frequency (Appendix~\hyperref[sec:app-B]{B}). We compare this reference curve with the simulated wall spectrum. If not stated otherwise, the following material parameters are adopted for subsequent calculations: $J_0 = 3.22J_2$, $J_1 = 6.53J_2$, $K = 0.6J_2$, $J_2 = 8.2 \times 10^{-24} \,\text{J} $, $S = 1.5$, $M_s = 6.19 \times 10^5 \, \text{A/m}$, $a = 0.291\,\mathrm{nm}$, and $\gamma = 1.76 \times 10^{11} \, \mathrm{rad/(T\cdot s)}$. The ratios $J_0/J_2$, $J_1/J_2$, and $K/J_2$ are those calculated for monolayer Cr$_2$Te$_2$O~\cite{ref33} and used in Ref.~\cite{ref39}.

For scattering at a straight wall along $y$, we write $q=k_{b,y}$. Time independence and translation symmetry along the wall give conservation of energy and of the momentum component parallel to the wall. For confluence [Fig.~\ref{fig:channels}(c)] these conditions are
\begin{equation}
 \omega_c=\omega_i+\omega_b,\qquad k_{c,y}=k_{i,y}+q .
 \label{eq:confluence}
\end{equation}
In stimulated splitting [Fig.~\ref{fig:channels}(d)], the incoming bulk magnon creates an outgoing bulk magnon and adds one quantum to the populated bound mode, giving
\begin{equation}
 \omega_s=\omega_i-\omega_b,\qquad k_{s,y}=k_{i,y}-q .
 \label{eq:splitting}
\end{equation}

For an outgoing mode on branch $\sigma$, inversion of the bulk dispersion at the conserved $k_y$ gives the transmitted normal wave numbers
\begin{align}
 k_{c,x}^{\sigma}&=\mathcal K_\sigma(\omega_c,k_{i,y}+q),\label{eq:kcx}\\
 k_{s,x}^{\sigma}&=\mathcal K_\sigma(\omega_s,k_{i,y}-q).\label{eq:ksx}
\end{align}
To evaluate $\mathcal K_\sigma$, write $c=\cos(k_xa)$ and $E=\omega/\Lambda$. The characteristic equation from Eq.~\eqref{eq:dynamics_matrix} is $(d_A-\sigma E)(d_B+\sigma E)=J_0^2$. Set $U_A=d_A|_{c=0}-\sigma E$ and $U_B=d_B|_{c=0}+\sigma E$. Since the two factors are $U_A-2J_1c$ and $U_B-2J_2c$, the candidate roots are
\begin{equation}
 c=\frac{J_1U_B+J_2U_A
 \ \pm\sqrt{(J_1U_B-J_2U_A)^2+4J_1J_2J_0^2}}
 {4J_1J_2}.
 \label{eq:K_func}
\end{equation}
We retain roots in $[-1,1]$ that satisfy Eq.~\eqref{eq:disp_bulk}. The sign of $k_x=\pm a^{-1}\arccos c$ is chosen so that the group velocity $\mathbf v_{g,\sigma}=\nabla_{\mathbf k}\omega_\sigma$ points toward the detector. At fixed $\omega$ and $k_y$, these tests specify the open outgoing branches.

The open branches can also be stated in closed form. From Eq.~\eqref{eq:disp_bulk}, $\partial\omega_\sigma/\partial(-c)=\Lambda[(J_1+J_2)\bar d/(\bar d^2-J_0^2)^{1/2}+\sigma(J_1-J_2)]>0$ for both $\sigma$, so at fixed $k_y$ each branch increases monotonically with $|k_x|$ up to the zone boundary. Branch $\sigma$ therefore has a real $k_x$ on the cut $k_y=\pm q$ if and only if
\begin{equation}
 \omega_\sigma(0,q)\leq\omega\leq\omega_\sigma(\pi/a,q).
 \label{eq:window}
\end{equation}
At either band edge the normal group velocity vanishes. Inside the window the transmitted wave has $k_x>0$. The same conditions with $k_x<0$ describe sidebands emitted back into the incident domain, which we do not analyze here. For the wall along $y$ and $J_1>J_2$, the right-handed branch is the one that is stiff along the wall normal, and its window in Eq.~\eqref{eq:window} is wide. The left-handed branch is soft along the normal, and its window is narrow and lies inside the right-handed one (Fig.~\ref{fig:splitting}). For $J_1=J_2$ the two branches are degenerate and the two windows coincide. Because $\mathbf v_{g,\sigma}$ is normal to the isofrequency contour and need not be parallel to $\mathbf k$, the two outgoing waves generally propagate in different directions, even where their wave vectors are close.

Excitation of an open branch also requires a coupling to the incident and bound modes. Appendix~\hyperref[sec:app-C]{C} derives the form of the corresponding matrix element from the cubic energy of the wall.

\section*{III. SIMULATIONS}\label{sec:sims}

To test the dispersion and scattering predictions, we solve the Landau--Lifshitz--Gilbert equation in MuMax3~\cite{ref66} for two exchange-coupled magnetic layers. Each layer contains $1300\times800$ cells with in-plane spacing and layer thickness $a=0.291$ nm, so that each cell represents one spin of Eq.~\eqref{eq:hamiltonian} and the sample measures $378\times233$ nm$^2$. The model includes exchange and easy-axis anisotropy. The demagnetizing field is disabled; the consequences of this choice are discussed in Sec.~\hyperref[sec:discussion]{IV}. The Gilbert damping is $0.001$ in the interior and increases towards the sample edges to absorb outgoing waves. Figure~\ref{fig:dispersion}(a) shows the bulk magnon dispersion from Eq.~\eqref{eq:disp_bulk}. Figure~\ref{fig:dispersion}(b) shows the bound-mode dispersion from Eq.~\eqref{eq:disp_bound} for walls oriented in two directions. The right-handed branch for propagation along $x$ coincides with the left-handed branch along $y$, as expected from the interchange of the two in-plane exchange couplings. The Fourier spectra in Figs.~\ref{fig:dispersion}(c) and (d) show the corresponding branches for propagation along $x$ and $y$.

\begin{figure}[t]
    \centering
    \includegraphics[width=\linewidth]{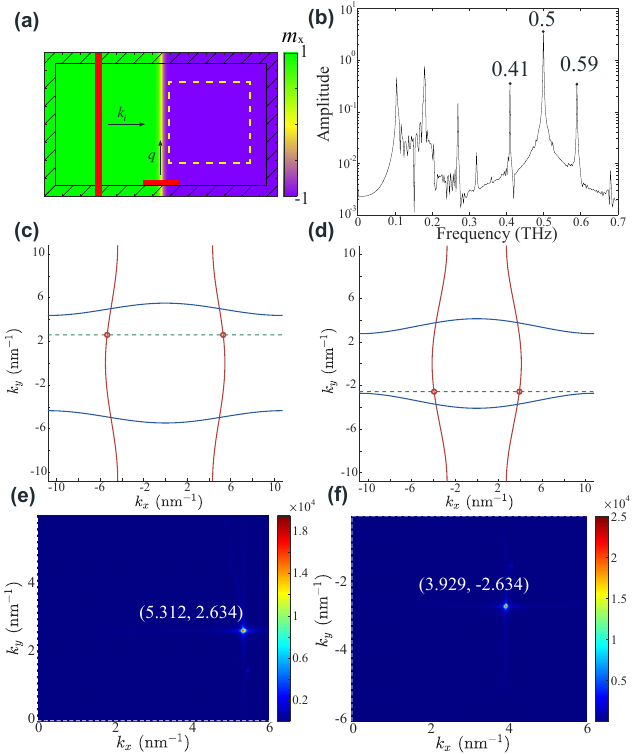}
    \caption{Three-magnon sidebands for $f_i=0.50$ THz and $f_b=0.09$ THz. (a) The vertical and horizontal red strips mark the bulk and wall drives, respectively. Arrows indicate normal incidence and along-wall propagation. The yellow dashed box encloses the detection region, hatching marks the absorbing boundary, and the color bar gives $m_x$. (b) Temporal spectrum of $m_z$. Five peaks form the series $f_i+nf_b$, $n=-2,\ldots,2$, at $0.32$, $0.41$, $0.50$, $0.59$, and $0.68$ THz. (c,d) Bulk isofrequency contours for confluence ($0.59$ THz) and splitting ($0.41$ THz). Red and blue denote right- and left-handed branches. Green dashed lines mark the conserved $k_y$, and circles mark the intersections. (e,f) Spatial Fourier amplitudes in the detection region at the respective sideband frequencies.}
    \label{fig:sidebands}
\end{figure}

\begin{figure}[t]
    \centering
    \includegraphics[width=\linewidth]{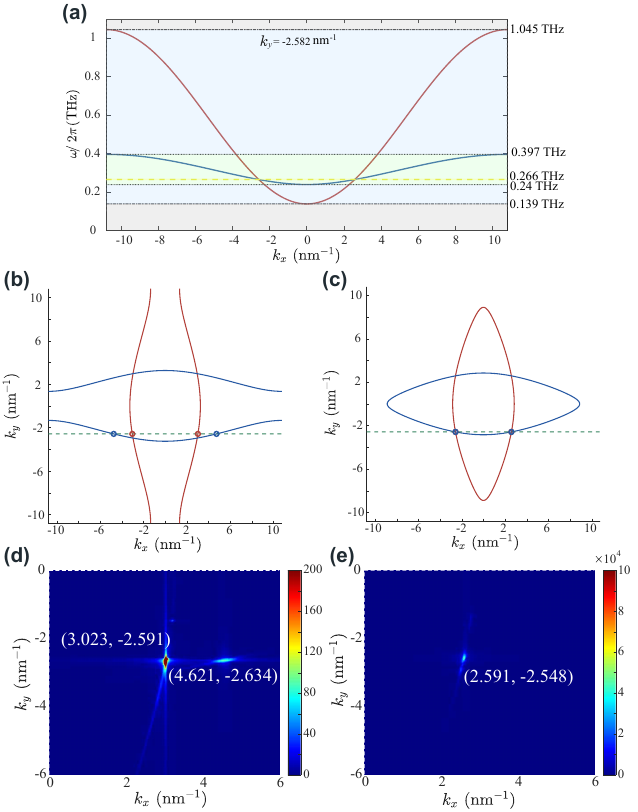}
    \caption{Frequency dependence of stimulated splitting. (a) Right-handed (red) and left-handed (blue) bulk dispersions at $k_y=-2.582\,\mathrm{nm}^{-1}$. (b,c) Isofrequency contours at $0.310$ and $0.266$ THz. Green dashed lines mark the conserved $k_y$. (d,e) Spatial Fourier amplitudes of $m_z$ at the corresponding difference frequencies, measured in the yellow dashed box in Fig.~\ref{fig:sidebands}(a). The markers in (b) predict distinct normal wave numbers, whereas the markers in (c) coincide at the crossing. Panel (d) uses a restricted color scale to make the weaker peak visible. Figure~\ref{fig:266polarization} separates the two polarizations at the crossing in (e).}
    \label{fig:splitting}
\end{figure}

In Figs.~\ref{fig:sidebands} and~\ref{fig:splitting}, the incident drive is uniform along the wall and the bulk wave is incident normally, so $k_{i,y}=0$. A field $B_i(0,\cos\omega_i t,\sin\omega_i t)$ in the left domain excites the bulk wave. A second field $B_b(\cos\omega_b t,\sin\omega_b t,0)$ at the lower end of the wall excites the bound wave [Fig.~\ref{fig:sidebands}(a)]. The first field rotates transverse to the equilibrium magnetization in the incident domain. The second rotates transverse to the ordered direction at the wall center. Both drives act on the top layer with amplitude $B_i=B_b=0.2$ T. With the convention of Eq.~\eqref{eq:dynamics_matrix}, these drives preferentially excite the right-handed bulk and bound modes, respectively. In Fig.~\ref{fig:sidebands}, $f_i=\omega_i/(2\pi)=0.50$ THz is above the bulk gap of $0.103$ THz, while $f_b=\omega_b/(2\pi)=0.09$ THz is below it. Equation~\eqref{eq:disp_bulk} gives the incident normal wave number $4.806\,\mathrm{nm}^{-1}$, and the reference dispersion Eq.~\eqref{eq:disp_bound} gives the bound wave number $q_{\rm ref}=2.582\,\mathrm{nm}^{-1}$ of the right-handed branch at $f_b$.

The $m_z$ spectrum on the transmitted side of the wall [Fig.~\ref{fig:sidebands}(b)] contains five peaks in the series centered on the incident frequency. The peaks at $0.41$ and $0.59$ THz are the difference and sum sidebands, respectively. The two outer peaks at $0.32$ and $0.68$ THz occur at $f_i\mp2f_b$, consistent with a further scattering step involving the bound wave. For the first sidebands, Eqs.~\eqref{eq:confluence} and \eqref{eq:splitting} fix $k_{c,y}=+q$ and $k_{s,y}=-q$. At both output frequencies, the horizontal line at the required $k_y$ intersects only the right-handed isofrequency contour [Figs.~\ref{fig:sidebands}(c,d)]. The left-handed branch has no real $k_x$ at the required $k_y$, so it cannot carry either sideband.

For confluence, the predicted wave vector is $(5.335,2.582)\,\mathrm{nm}^{-1}$. The peak in Fig.~\ref{fig:sidebands}(e) lies at $(5.312,2.634)\,\mathrm{nm}^{-1}$. For splitting the predicted and measured vectors are $(3.921,-2.582)$ and $(3.929,-2.634)\,\mathrm{nm}^{-1}$, respectively [Fig.~\ref{fig:sidebands}(f)]. The $500\times500$-cell detection window gives a Fourier grid spacing of $2\pi/(500a)=0.0432\,\mathrm{nm}^{-1}$. In units of this spacing, the measured $k_x$ deviates from the prediction by $-0.5$ for confluence and $+0.2$ for splitting, and $|k_y|$ exceeds $q_{\rm ref}$ by $1.2$ in both cases. Evaluated at the two measured wave vectors, Eq.~\eqref{eq:disp_bulk} gives right-handed frequencies of $0.587$ and $0.411$ THz, within $3$ GHz of the sideband frequencies. In this case the branch assignment follows from the single contour intersected in each of Figs.~\ref{fig:sidebands}(c) and (d).

To test whether the right-handed incident and bound modes can generate a left-handed split wave, we vary the incident frequency while keeping the bound-wave drive at $f_b=0.090$ THz. Lowering $f_i$ from $0.500$ to $0.400$ and then to $0.356$ THz shifts the difference frequency $f_s=f_i-f_b$ from $0.410$ to $0.310$ and then to $0.266$ THz. We compare all three cases with the same cut through the bulk dispersion in Fig.~\ref{fig:splitting}(a). At $k_y=-q_{\rm ref}$, the right-handed branch spans approximately $0.139$--$1.045$ THz, and the left-handed branch spans $0.240$--$0.397$ THz [Eq.~\eqref{eq:window}]. Only the right-handed branch is open below $0.240$ THz or above $0.397$ THz within the accessible band. The low-frequency interval is a prediction of this dispersion cut and is not simulated here. In the high-frequency interval, Figs.~\ref{fig:sidebands}(e,f) show spatial spectra of the $0.59$ THz confluent wave and the $0.41$ THz split wave, respectively, with the corresponding isofrequency contours in panels (c,d). The dispersion is even in $k_y$, so the same thresholds apply at $+q_{\rm ref}$. Within the overlap interval, both branches can propagate. Their normal wave numbers coincide at the isolated crossing $|k_x|=|k_y|$, marked by the yellow dashed line in Fig.~\ref{fig:splitting}(a) at approximately $0.266$ THz.

\begin{figure*}[t]
    \centering
    \includegraphics[width=\textwidth]{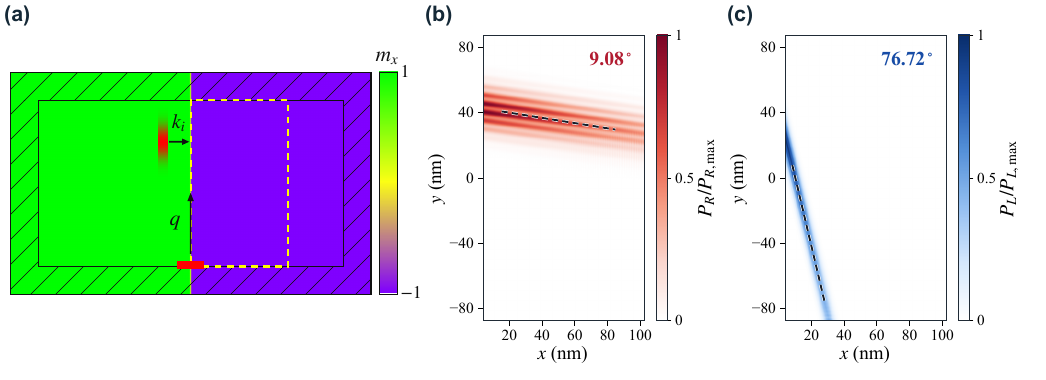}
    \caption{Spatial separation of the two chiralities at $f_s=0.310$ THz for $f_i=0.400$ THz and $f_b=0.090$ THz. (a) The background shows the equilibrium $m_x$ of the top layer. As in Fig.~\ref{fig:sidebands}(a), red strips mark the drives, arrows indicate propagation, and hatching marks the absorbing boundary. The red shading of the vertical strip follows the Gaussian amplitude of the incident drive. Both strips are widened for clarity. The yellow dashed box marks the $352\times600$-cell detection region. (b,c) Spectral power of the right- and left-handed components of the transmitted split wave, respectively, reconstructed using Eq.~\eqref{app:realpower}. Each map is normalized to its own maximum in the displayed region ($x\geq4$ nm). Dashed lines are linear fits to the transverse power centroids. Angles are measured from the wall normal ($+x$) toward $-y$.}
    \label{fig:beams}
\end{figure*}

At $f_s=0.310$ THz, Fig.~\ref{fig:splitting}(b) gives positive $k_x$ roots of $3.032$ and $4.744\,\mathrm{nm}^{-1}$ for the right- and left-handed branches, respectively. Figure~\ref{fig:splitting}(d) resolves two features at distinct wave vectors, with the smaller-$k_x$ feature stronger in the displayed bottom layer. The marked coordinates are $(3.023,-2.591)$ and $(4.621,-2.634)\,\mathrm{nm}^{-1}$. The right-handed peak lies within $0.2$ grid spacings of the prediction in both components. The left-handed peak is displaced by $1.2$ grid spacings in $|k_y|$ and by $2.8$ in $k_x$. The larger offset in $k_x$ follows from the shallow left-handed contour, which is almost parallel to the cut [Fig.~\ref{fig:splitting}(b)]: along this contour $k_x$ changes by about four grid spacings for each grid spacing in $k_y$. Evaluated at the two marked wave vectors, Eq.~\eqref{eq:disp_bulk} gives $0.309$ THz for the right-handed and $0.312$ THz for the left-handed branch, so both peaks lie on their isofrequency contours to within $2$ GHz. As an independent check, we take the complex $m_z$ Fourier amplitudes of both layers at each marked wave vector and $0.310$ THz, applying a Hann window in time and along each spatial axis. The top-to-bottom amplitude ratios are $5.57$ and $0.135$, respectively. Evaluating the eigenvectors of Eq.~\eqref{eq:dynamics_matrix} at these same marked wave vectors gives amplitude ratios of $5.53$ for the right-handed branch and $0.1325$ for the left-handed branch. The reversal of the dominant layer provides a second check on the branch assignments.

For $f_i=0.356$ THz the difference-frequency mode at $f_s=0.266$ THz falls at the crossing within the frequency resolution [Fig.~\ref{fig:splitting}(c)]. Figure~\ref{fig:splitting}(e) shows one peak at $(2.591,-2.548)\,\mathrm{nm}^{-1}$ close to the theoretical value $(2.582,-2.582)\,\mathrm{nm}^{-1}$. At this crossing, the peak position alone cannot distinguish the two chiral contributions. We therefore project the transmitted signal from a longer recording at the same drive frequencies onto its two circular polarization components. The resulting spectra show a dominant right-handed component and a much weaker left-handed component near the crossing, as shown in Fig.~\ref{fig:266polarization} (Appendix~\hyperref[sec:app-D]{D}). The steep right-handed ridge and the shallow left-handed ridge each follow the corresponding isofrequency contour in Fig.~\ref{fig:splitting}(c). The identification of the left-handed signal rests on this agreement with the left-handed contour. At the Fourier pixel nearest the predicted crossing, the left-handed spectral power lies about $70$ dB below the right-handed one.

At each of these two difference frequencies, both outgoing chiralities can arise from the same right-handed incident and bound modes. In the cubic wall interaction, the outgoing mode enters through its precession on each layer. Projection onto either outgoing chirality gives a symmetry-allowed splitting term, with a separate overlap of the three modes inside the wall (Appendix~\hyperref[sec:app-C]{C}). Thus neither outgoing chirality is forbidden, and both can be excited at the same difference frequency. Their relative strength is set by the overlap integrals in Eq.~\eqref{app:modevertex}, which we do not evaluate here.

At $f_s=0.310$ THz the two outputs in Fig.~\ref{fig:splitting}(d) also differ in their direction of propagation. From Eq.~\eqref{eq:disp_bulk}, the group velocities at the two predicted wave vectors [Fig.~\ref{fig:splitting}(b)] are approximately $(649,-106)$ m/s for the right-handed wave and $(138,-563)$ m/s for the left-handed wave. The right-handed sideband thus leaves the wall at about $9^\circ$ from the wall normal, whereas the left-handed sideband leaves at about $76^\circ$, almost along the wall [Fig.~\ref{fig:channels}(b)]. The two beams of opposite chirality are therefore expected to leave the wall about $67^\circ$ apart.

With the extended incident drive in Fig.~\ref{fig:sidebands}(a), waves emitted from different parts of the wall overlap. To resolve the two paths, we repeat the simulation at $f_i=0.400$ THz and $f_b=0.090$ THz, changing only the spatial profile of the incident drive [Fig.~\ref{fig:beams}(a)]. We use a Gaussian envelope $B_i(y)=B_0\exp[-(y-y_0)^2/(2w^2)]$ with $B_0=0.2$ T, $w=12$ nm, and $y_0=43.65$ nm measured from the sample center. The finite width and uniform phase give a distribution of $k_{i,y}$ centered at zero. For a bound wave traveling along $+y$, Eq.~\eqref{eq:splitting} shifts this distribution to the vicinity of $k_{s,y}=-q$. To follow this splitting channel, we reconstruct the two circular components at $0.310$ THz from all $k_y<0$, without restricting $k_x$ or selecting a propagation angle (Appendix~\hyperref[sec:app-D]{D}).

For a narrow wave-vector distribution, the beam travels approximately along the group velocity at its central wave vector. Figures~\ref{fig:beams}(b) and~\ref{fig:beams}(c) show two beams emerging from the same segment of the wall. The right-handed beam travels nearly normal to the wall and the left-handed beam nearly parallel to it. Fits to their transverse power centroids give angles of $9.1^\circ$ and $76.7^\circ$, respectively. Their angular separation of $67.6^\circ\pm 0.4^\circ$ (Appendix~\hyperref[sec:app-D]{D}) is close to the $67^\circ$ predicted for normal incidence.

\section*{IV. DISCUSSION AND CONCLUSION}\label{sec:discussion}

Before concluding, we comment on the scope of these results. First, the selection of the outgoing chirality is kinematic and general within the model. For any $q$ the two windows are given by Eq.~\eqref{eq:window}, and oblique incidence only shifts the cut to $k_y=k_{i,y}\pm q$. For the wall along $y$ the wide window belongs to the right-handed branch. Under a $90^\circ$ rotation of the wall the two bulk branches interchange [Eq.~\eqref{eq:disp_bulk}]. For $J_1=J_2$ the branches are degenerate and both chiralities are open at every sideband frequency, so the frequency windows are a consequence of the altermagnetic splitting.

Second, the present analysis establishes which outgoing branches are open and, through Appendix~\hyperref[sec:app-C]{C}, that neither is forbidden by the form of the cubic interaction. It does not give the conversion efficiency. In the simulations the left-handed output is much weaker than the right-handed one [Figs.~\ref{fig:splitting}(d) and~\ref{fig:266polarization}]. The different propagation directions seen in Fig.~\ref{fig:beams} illustrate why a finite detector can sample the two beams unequally. The ratio of spectral peak heights alone therefore cannot determine the branching ratio. Extracting that ratio from simulations requires comparing the outgoing energy fluxes. Predicting it from the microscopic interaction requires evaluating Eq.~\eqref{app:modevertex}.

Third, the simulations omit the dipolar interaction. In altermagnets this interaction couples magnons of opposite chirality and opens an anticrossing where their branches cross~\cite{ref39}. The case of Fig.~\ref{fig:splitting}(c,e) lies at such a crossing. We therefore expect the outgoing modes near $0.266$ THz to be hybridized when the dipolar field is included, whereas the assignments away from the crossing should be less affected. A quantitative treatment is left for future work.

Fourth, the wavelengths involved are short. In Fig.~\ref{fig:sidebands}, the incident and bound waves have wavelengths of about $4.5a$ and $8.4a$, and the wall width parameter is $\Delta\simeq1.77a$. For a given along-wall wave number, the propagation condition in Eq.~\eqref{eq:window} follows exactly from the lattice dispersion of Eq.~\eqref{eq:disp_bulk}. The numerical band edges for a fixed drive frequency $f_b$ depend on the estimate of $q$ from Eq.~\eqref{eq:disp_bound}. The continuum results of the Appendices serve as qualitative guides at these scales. Since the windows of Eq.~\eqref{eq:window} exist for any $q$, the selection rule is not tied to this regime.

In a bilayer altermagnet, the momentum carried by a bound magnon along a domain wall selects the cut through the bulk spectrum sampled by a three-magnon sideband. At high sideband frequencies a single right-handed branch is open. Within the overlap interval, two peaks in the split signal have the distinct wave vectors and layer weights expected for opposite chiralities. At the branch crossing, the two outgoing branches share the same wave vector. Polarization-resolved spectra reveal a dominant right-handed component and a much weaker left-handed component near this wave vector. For a bound wave traveling along $+y$, a localized incident drive at $0.400$ THz reveals two spatially distinct beams of opposite chirality at $0.310$ THz. Their directions agree with those predicted by the bulk group velocities. The cubic interaction permits a right-handed incident bulk magnon to split into an additional magnon in the populated right-handed bound mode and an outgoing bulk magnon of either chirality. These results identify the frequency of the sideband and the wave number of the bound magnon as two parameters that select the chirality, and the propagation direction, of magnons emitted from an altermagnetic domain wall.

\begin{acknowledgments}
This work was funded by the National Key R\&D Program of China (No.~2025YFA1411302 and No.~2022YFA1402802), the National Natural Science Foundation of China (NSFC) (Nos.~12625405, 12374103, and 12434003), and Sichuan Science and Technology Program (No.~2025NSFJQ0045). Z. Z. acknowledges the financial support from NSFC (Grant No. 125B2070). Z. J. acknowledges the financial support from NSFC (Grant No. 12404125).
\end{acknowledgments}

\section*{DATA AVAILABILITY}
The data that support the findings of this article are not publicly available. The data are available from the authors upon reasonable request.

\appendix\setcounter{secnumdepth}{1}

\section{Equilibrium texture of the bilayer wall}\label{sec:app-A}

The bulk wave scatters where the staggered magnetization turns between the two domains. To find that texture from Eq.~\eqref{eq:hamiltonian}, write the unit layer magnetizations as $\mathbf m_\ell=\mathbf S^\ell/S$ and separate their common and staggered components,
\[
  \mathbf m=\tfrac12(\mathbf m_A+\mathbf m_B),\qquad
  \mathbf n=\tfrac12(\mathbf m_A-\mathbf m_B).
\]
The unit-length constraints imply $\mathbf n\cdot\mathbf m=0$ and $\mathbf n^2+\mathbf m^2=1$. Thus $\mathbf m=0$ describes an antiparallel pair, while a finite $\mathbf m$ measures the interlayer canting. For a unit spin field $\mathbf s$ on either layer, $\mathbf s\cdot\partial_i\mathbf s=0$ and $\mathbf s\cdot\partial_i^2\mathbf s=-|\partial_i\mathbf s|^2$. Expanding one bond along $i=x,y$ gives
\[
 \mathbf s(\mathbf r)\cdot\mathbf s(\mathbf r+a\hat{\mathbf i})
 =1-\tfrac12a^2|\partial_i\mathbf s|^2+\cdots .
\]
Each in-plane bond is counted once in Eq.~\eqref{eq:hamiltonian}. Multiplying the bond energy by the site density $a^{-2}$ gives $(J_{\ell i}S^2/2)|\partial_i\mathbf m_\ell|^2$ per unit area. On inserting $\mathbf m_{A,B}=\mathbf m\pm\mathbf n$, the interchange of $J_1$ and $J_2$ between layers reverses the mixed-gradient coefficient between $x$ and $y$. The on-site interlayer scalar product is $2\mathbf m^2-1$. Up to a uniform constant, the resulting continuum energy is
\begin{equation}
\begin{aligned}
 E={}&\int d^2r\,\big\{ A_0\mathbf m^2
                  -D(n_x^2+m_x^2)\\
     &\quad + A_1[|\nabla\mathbf n|^2+|\nabla\mathbf m|^2]\\
     &\quad + A_2[\partial_x\mathbf m\cdot\partial_x\mathbf n
                 -\partial_y\mathbf m\cdot\partial_y\mathbf n]\big\},\\
 A_0={}&2J_0S^2/a^2,\qquad D=2KS^2/a^2,\\
 A_1={}&S^2(J_1+J_2)/2,\qquad A_2=S^2(J_1-J_2).
\end{aligned}
\label{app:continuum}
\end{equation}
Here $A_0$ penalizes a net moment, $D$ favors the easy axis, and $A_1$ penalizes spatial variation. Only the term proportional to $A_2$ is linear in a gradient of $\mathbf m$ for a prescribed nonuniform $\mathbf n$. It is therefore the term that can drive canting inside a wall. These coefficients multiply an area integral. With $dV=a\,d^2r$, the corresponding volume-density coefficients are obtained by dividing by $a$.

Take a straight wall of length $L_y$ along $y$. To find a reference profile, first constrain the layers to remain antiparallel. Write $\mathbf m=0$ and $\mathbf n=\mathbf e_3(\theta)=(\cos\theta,0,\sin\theta)$, so that $\theta(x)$ is the angle of the staggered magnetization to $+\hat{\mathbf x}$. A $180^\circ$ wall has $\theta(-\infty)=0$ and $\theta(+\infty)=\pi$. Measuring the energy relative to the uniform domains, minimization of Eq.~\eqref{app:continuum} gives
\begin{align}
 E[\theta]/L_y&=\int dx\,\big[A_1(\theta')^2+D\sin^2\theta\big],\nonumber\\
 -2A_1\theta''+D\sin 2\theta&=0 .
 \label{app:wall}
\end{align}
A prime denotes $d/dx$. Multiplying the wall equation by $\theta'$ and using $\theta'(\pm\infty)=0$ gives the first integral. Choosing the increasing solution with its center at $x=0$ then gives the Walker profile,
\begin{align}
 A_1(\theta')^2&=D\sin^2\theta,\qquad
 \Delta=\sqrt{A_1/D},\label{app:first}\\
 \cos\theta_0&=-\tanh\xi,\quad
 \sin\theta_0=\operatorname{sech}\xi,\quad \xi=x/\Delta .
 \label{app:walker}
\end{align}
In Eq.~\eqref{app:walker}, $\cos\theta_0$ and $\sin\theta_0$ are the $x$ and $z$ components of the static staggered magnetization. It points along $+\hat{\mathbf x}$ in the left domain, through $+\hat{\mathbf z}$ at the wall center and toward $-\hat{\mathbf x}$ in the right domain. The length $\Delta$ sets the distance over which it turns. This is the static reference for both the localized mode in Appendix~\hyperref[sec:app-B]{B} and the interaction in Appendix~\hyperref[sec:app-C]{C}.

\begin{figure}[tb]
    \centering
    \includegraphics[width=\columnwidth]{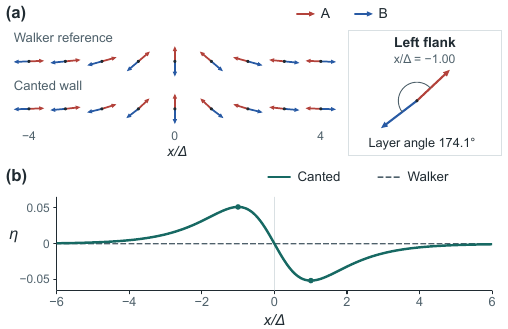}
    \caption{Equilibrium bilayer wall in the continuum approximation, calculated with the parameters of Sec.~\hyperref[sec:model]{II} ($J_0/J_2=3.22$, $J_1/J_2=6.53$, and $K/J_2=0.6$).
    (a) Layer magnetizations at the same positions across the wall, shown for the antiparallel Walker reference (upper row) and for the canting obtained from Eq.~\eqref{app:canting} (lower row). Red and blue arrows denote layers A and B, respectively. The $+x$ and $+z$ directions point right and up, respectively. The inset enlarges the pair on the left flank at the maximum of $\eta$, preserving its calculated angle. (b) Signed canting $\eta(x)=\mathbf m\cdot\mathbf e_1$ for the canted wall (solid) and the Walker reference (dashed). The dots mark the extrema. The arrows in (a) use $\mathbf m_{A,B}=\eta\mathbf e_1\pm\sqrt{1-\eta^2}\,\mathbf e_3$ on the Walker profile.}
    \label{fig:wall-canting}
\end{figure}

We now release the antiparallel constraint. With $\mathbf e_1=\partial_\theta\mathbf e_3$, write $\mathbf m=\eta\mathbf e_1+\zeta\hat{\mathbf y}$ and $\mathbf n=(1-\eta^2-\zeta^2)^{1/2}\mathbf e_3$. The in-plane canting amplitude $\eta$ measures the net moment along $\mathbf e_1$ in the rotation plane of the wall. Since $\mathbf e_3'=\theta'\mathbf e_1$ and $\mathbf e_1'=-\theta'\mathbf e_3$, the mixed gradient is $\theta'\eta'$ to first order. On the Walker profile the out-of-plane component contributes $\int dx\,\{A_1(\zeta')^2+[A_0+D\cos(2\theta_0)]\zeta^2\}$. For the parameters used here $A_0>D$, so this contribution is minimized by $\zeta=0$ with vanishing boundary values. Keeping the remaining terms through second order in $\eta$ gives the joint energy of rotation and canting,
\begin{equation}
\begin{aligned}
 E[\theta,\eta]/L_y=\int dx\,\big\{&
 A_1(\theta')^2+D\sin^2\theta+A_1(\eta')^2\\
 &+A_2\theta'\eta'+(A_0+D\cos 2\theta)\eta^2\big\}
\end{aligned}
\label{app:joint}
\end{equation}
Varying the mixed term with respect to $\eta$ and integrating by parts gives the source $A_2\theta''$ in the linearized canting equation,
\begin{equation}
 -2A_1\eta''+2(A_0+D\cos 2\theta_0)\eta
       =A_2\theta_0'',\qquad \eta(\pm\infty)=0 .
 \label{app:canting}
\end{equation}
At fixed mean stiffness $\eta$ is first order in $A_2$. Variation with respect to $\theta$ adds $A_2\eta''+2D\eta^2\sin 2\theta$ to the right-hand side of Eq.~\eqref{app:wall}, so the feedback on $\theta$ starts at second order. This is why the source in Eq.~\eqref{app:canting} can be evaluated on the Walker profile. Its odd parity produces canting of opposite signs on the two flanks of the wall. Figure~\ref{fig:wall-canting} compares the Walker reference with the solution of Eq.~\eqref{app:canting} for the parameters of Sec.~\hyperref[sec:model]{II}. The canting reaches $\max|\eta|\simeq0.051$ near $|x|=\Delta$, where the layer moments enclose an angle of about $174.1^\circ$. Since $\Delta/a\simeq1.77$, this value is a continuum estimate. This canting tilts the layer moments away from exact antiparallel alignment. The interlayer exchange term in the cubic density of Appendix~\hyperref[sec:app-C]{C} thus acquires a nonzero coefficient where the wall is canted. In Eq.~\eqref{app:cantedvertex} this coefficient is proportional to $\sin(\Theta_A-\Theta_B)$, which vanishes for antiparallel layer moments.

\section{Bulk gap and the mode guided by the wall}\label{sec:app-B}

Figure~\ref{fig:dispersion} compares waves in a uniform domain with a mode that propagates along the wall. Gapless, chirally split magnons bound to altermagnetic domain walls were predicted in Ref.~\cite{ref59}. A continuum analysis of the bound and scattering states for different wall orientations is given in Ref.~\cite{ref60}. Here we collect the continuum results needed to interpret the simulations. In the uniform domain, put $P=D+A_1(k_x^2+k_y^2)$ and $\delta=(A_2/2)(k_x^2-k_y^2)$. The layer stiffnesses for transverse fluctuations are $P+\delta$ and $P-\delta$. Interlayer exchange adds $A_0/2$ to both diagonal stiffnesses and couples the layers with the same magnitude. Opposite equilibrium moments give opposite precession signs, so the continuum analogue of Eq.~\eqref{eq:dynamics_matrix} gives
\begin{equation}
 \left(\frac{M_s a}{\gamma}\omega-\sigma\delta\right)^2
       = (P+A_0/2)^2-(A_0/2)^2 .
 \label{app:bulkdet}
\end{equation}
The positive-frequency root for each circular polarization and the common gap in ordinary frequency are
\begin{align}
 \omega_\sigma(\mathbf k)
 &=\frac{\gamma}{M_s a}
     \big[\sqrt{P(A_0+P)}+\sigma\delta\big],\label{app:bulk}\\
 f_\Gamma
 &=\frac{\gamma}{2\pi}\,
     \frac{2S^2}{M_s a^3}\sqrt{K(J_0+K)} .
 \label{app:gap}
\end{align}
The anisotropic term $\sigma\delta$ splits the branches away from the symmetry directions $k_x=\pm k_y$. At the zone center both give the same $f_\Gamma$ as the lattice dispersion in Eq.~\eqref{eq:disp_bulk}. The $0.09$ THz excitation in Fig.~\ref{fig:sidebands} lies below this bulk gap.

The wall supports a low-frequency excitation because a uniform shift $X$ of its center in a translationally invariant continuum costs no energy. On the equal-stiffness wall ($J_1=J_2$), this displacement produces the angle fluctuation $\delta\theta(x)=-X\theta_0'(x)$. It is largest where the static spins turn and vanishes in the uniform domains. For a fluctuation with along-wall wave number $q$, the common spatial operator on this wall is
\begin{equation}
 L(q)=-A_1\partial_x^2+D\cos 2\theta_0+A_1q^2 ,
 \qquad q=k_y .
 \label{app:operator}
\end{equation}
Differentiating the static wall equation~\eqref{app:wall} gives $L(0)\theta_0'=0$. Since $L(q)=L(0)+A_1q^2$, the same localized envelope has eigenvalue $A_1q^2$ at finite $q$. Projecting the two-layer dynamics onto that envelope gives
\begin{equation}
\begin{aligned}
 \phi_0(x)&=\frac{\operatorname{sech}(x/\Delta)}{\sqrt{2\Delta}},\\
 \omega_b(q)&=\frac{\gamma}{M_s a}
       \sqrt{A_1q^2(A_0+A_1q^2)} .
\end{aligned}
\label{app:bound}
\end{equation}
The first line gives the amplitude across the wall. The second gives the frequency for propagation along it. It vanishes at $q=0$ and agrees at long wavelengths with Eq.~\eqref{eq:disp_bound} for equal stiffnesses. This gapless branch provides the reference for interpreting the below-gap wall drive in Sec.~\hyperref[sec:sims]{III}.

For the actual ratio $J_1/J_2=6.53$, one can test that reference by applying the layer-$A$ in-plane fluctuation operator on the collinear wall to the same $\phi_0$ at $q=0$. Its normal stiffness is $S^2J_1=A_1+A_2/2$, giving
\begin{equation}
 \big[-S^2J_1\partial_x^2+D\cos 2\theta_0\big]\phi_0
 =-\frac{A_2}{2\Delta^2}\cos(2\theta_0)\,\phi_0 .
 \label{app:residual}
\end{equation}
The residual is nonzero and has the opposite sign on layer $B$. Thus the balanced envelope is no longer an exact common eigenfunction. Translation of the full canted equilibrium texture still gives a continuum zero mode. Figure~\ref{fig:dispersion}(b) shows the reference curves calculated from Eq.~\eqref{eq:disp_bound} for the unequal stiffnesses. The simulated Fourier spectra are shown in Figs.~\ref{fig:dispersion}(c) and (d).

\section{The wall interaction and the chirality of the split wave}\label{sec:app-C}

At the difference frequency in Fig.~\ref{fig:splitting}(d), two bulk branches can propagate. To see how the same incident and bound modes can populate both branches, we first obtain the local cubic energy on the reference wall of Appendix~\hyperref[sec:app-A]{A}. We then evaluate its coefficient for three specified normal modes. The formula for expansion about the canted equilibrium wall is given at the end of this section.

On the reference wall take $\theta=\theta_0$, $\mathbf e_1=\partial_\theta\mathbf e_3$ and $\mathbf e_2=\mathbf e_3\times\mathbf e_1$. With $u_\ell,v_\ell$ denoting the two real transverse fluctuations of layer $\ell$, the unit layer magnetizations are
\begin{align*}
 \mathbf m_A&=f_A\mathbf e_3+u_A\mathbf e_1+v_A\mathbf e_2,\\
 \mathbf m_B&=-f_B\mathbf e_3+u_B\mathbf e_1+v_B\mathbf e_2 .
\end{align*}
Here $f_\ell=\sqrt{1-\rho_\ell}$ and $\rho_\ell=u_\ell^2+v_\ell^2$. The basis rotates with $x$. This produces the term $2\theta'(f_Au_A'-u_Af_A')$ in $|\partial_x\mathbf m_A|^2$. Expanding $f_A=1-\rho_A/2+\cdots$ gives the cubic part $\theta'\mathcal G(u_A,v_A)$, with
\begin{equation}
 \mathcal G(u,v)=(u^2-v^2)u'+2uvv'.
 \label{app:cubicG}
\end{equation}
The opposite longitudinal component on layer $B$ gives the opposite sign. The easy-axis energy also contributes because $m_{A,x}=f_A\cos\theta-u_A\sin\theta$. The along-wall basis is uniform, and the interlayer scalar product on this collinear reference contains only even powers. The resulting cubic energy density is
\begin{align}
 \mathcal E_3={}&S^2\theta'
       [\kappa_A\mathcal G(u_A,v_A)-\kappa_B\mathcal G(u_B,v_B)]
       \notag\\
 &-\frac{KS^2}{a^2}\sin\theta\cos\theta\,(u_A\rho_A-u_B\rho_B),
 \label{app:cubicdensity}
\end{align}
where $\kappa_A=J_1/2$ and $\kappa_B=J_2/2$ follow from the bond counting of Eq.~\eqref{eq:hamiltonian}. The exchange contribution is weighted by the local rotation rate $\theta'$ and the anisotropy contribution by $\sin\theta\cos\theta$. Both weights vanish in the uniform domains. The cubic interaction is therefore localized where the bulk waves overlap the wall mode.

In terms of local Holstein--Primakoff fields, $u_A-iv_A=\sqrt{2/\mathcal S}\,c_A$ and $u_B+iv_B=\sqrt{2/\mathcal S}\,c_B$ to leading order. The opposite signs follow from the opposite equilibrium moments. Here $\mathcal S=S$ for microscopic spins and $\mathcal S=M_sa^3/(\hbar\gamma)$ for the simulated layer moment. The normal-ordered three-field contribution on the collinear reference from Eq.~\eqref{app:cubicdensity} is
\begin{align}
 H_3^{\rm col}={}&C_{\mathcal S}\int d^2r
 \sum_{\ell=A,B}\epsilon_\ell
 \left\{\kappa_\ell\theta'(c_\ell^\dagger)^2\partial_x c_\ell
 \right.\notag\\[-2pt]
 &\left.\hspace{15mm}
 -\frac{K}{a^2}\sin\theta\cos\theta\,
     (c_\ell^\dagger)^2c_\ell+\mathrm{H.c.}\right\},
 \label{app:vertexhp}
\end{align}
with $\epsilon_A=1$, $\epsilon_B=-1$, and $C_{\mathcal S}=\sqrt{2}\,S^2/\mathcal S^{3/2}$. The term $(c_\ell^\dagger)^2\partial_x c_\ell$ in Eq.~\eqref{app:vertexhp} creates two local quanta and annihilates one, with the derivative acting on the spatial profile of the annihilated field. To determine the chirality of the emitted bulk magnon, we project the cubic density in Eq.~\eqref{app:cubicdensity} onto the incident, bound, and outgoing modes.

Let $d_j$ annihilate a positive-frequency mode of the quadratic Hamiltonian with along-wall wave number $k_{y,j}$ and transverse profile $\mathbf F_j(x)$. With normalization length $L_y$, the four real fields $\mathbf X=(u_A,v_A,u_B,v_B)^{\mathrm T}$ have the equal-time expansion
\begin{equation}
 \mathbf X(x,y)=\sum_j
 \frac{\mathbf F_j(x)e^{ik_{y,j}y}d_j
       +\mathbf F_j^*(x)e^{-ik_{y,j}y}d_j^\dagger}{\sqrt{L_y}} .
 \label{app:modeprojection}
\end{equation}
The four components of $\mathbf F_j$ specify the amplitudes and relative phases on both layers. Equation~\eqref{app:modeprojection} assigns $\mathbf F_j$ to annihilation and $\mathbf F_j^*$ to creation. This conjugation is essential when comparing an incident and an emitted magnon of specified chirality.

For three distinct modes, let $\mathcal T(F,G,H)$ be the coefficient of $sth$ in the cubic density evaluated at $\mathbf X=sF+tG+hH$, including the derivatives of the profiles. This extracts all ways of placing the three modes in the local interaction. It is convenient to write the confluence term first, since its Hermitian conjugate describes splitting. For incident bulk and bound modes $i_{\sigma_i},b_\tau$ and outgoing bulk mode $o_{\sigma_o}$,
\begin{align}
 H_{3,\rm res}
 &=\sum_{o,i,b}\delta_{k_{y,o},\,k_{y,i}+q_b}\,
       \Gamma_{o;ib}\,d_o^\dagger d_i d_b+\mathrm{H.c.},
       \notag\\
 \Gamma_{o_{\sigma_o};\,i_{\sigma_i}b_\tau}
 &=\frac{1}{\sqrt{L_y}}\int dx\,
       \mathcal T(\mathbf F_{o_{\sigma_o}}^*,\mathbf F_{i_{\sigma_i}},\mathbf F_{b_\tau}),
 \label{app:modevertex}
\end{align}
where $q_b=k_{y,b}$. The $y$ integral gives the momentum constraint. The $x$ integral gives the coupling of these three modes through their overlap inside the wall. With the other two modes fixed, changing the outgoing chirality replaces its four-component profile $\mathbf F_{o_R}$ by $\mathbf F_{o_L}$. The layer amplitudes and relative phases entering the overlap then change, even when the two outgoing modes have the same wave vector. To make its polarization dependence explicit on the reference wall, set $(F_1,F_2,F_3)=(\mathbf F_o^*,\mathbf F_i,\mathbf F_b)$. Write $z^\ell_{\alpha,j}=(F_j)^\ell_1+i\alpha(F_j)^\ell_2$ for the two circular components ($\alpha=\pm1$) of profile $j$ on layer $\ell$. Then Eq.~\eqref{app:cubicdensity} gives
\[
\begin{aligned}
 \mathcal T_{\rm col}
 &=S^2\sum_{\ell,\alpha}\epsilon_\ell
   \sum_{\rm cyc} z^{\ell}_{\alpha,1}z^{\ell}_{\alpha,2}\\[-1pt]
 &\quad\times\left[\kappa_\ell\theta'\partial_x
      -\frac{K}{a^2}\sin\theta\cos\theta\right]z^{\ell}_{-\alpha,3}.
\end{aligned}
\]
The cyclic sum lets each profile occupy the differentiated slot. For splitting, take the Hermitian conjugate and denote the high-frequency incoming bulk mode by $i$. The coefficient of $d_o^\dagger d_b^\dagger d_i$ is $g_{o,b;i}=\Gamma_{i;ob}^*$. Its interaction-picture phase is $e^{i(\omega_o+\omega_b-\omega_i)t}$. Resonance and the $y$ integral give
\begin{equation}
 \omega_o=\omega_i-\omega_b,\qquad k_{y,o}=k_{y,i}-q_b .
 \label{app:splitselection}
\end{equation}
This recovers the difference frequency and conserved wave vector component used in Eq.~\eqref{eq:splitting}. A transmitted wave must also have a real $k_{x,o}$ with group velocity directed toward the detector.

\begin{figure*}[t]
    \centering
    \includegraphics[width=0.88\textwidth]{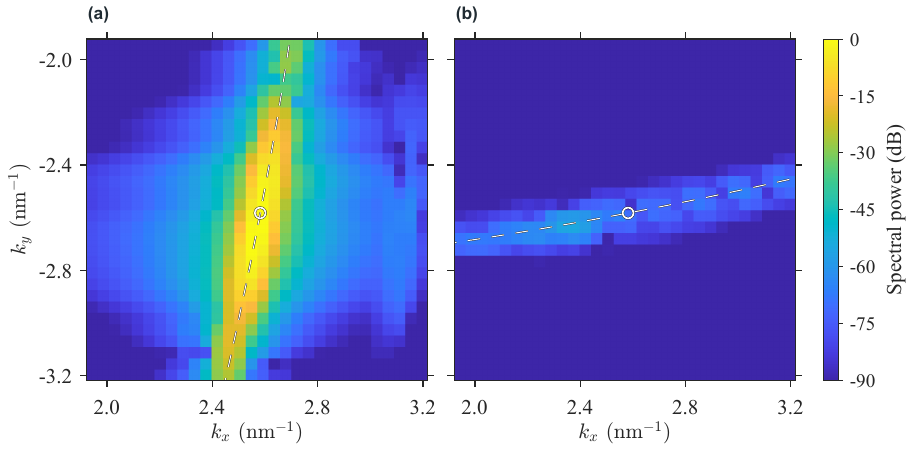}
    \caption{Polarization-resolved wave-vector spectra of the transmitted
    split wave at $0.266$ THz. (a) Right-handed and (b) left-handed spectral
    power of the staggered magnetization, from
    Eq.~\eqref{app:polarizationpower}. Both panels show
    $10\log_{10}(P/P_{\rm ref})$, where $P_{\rm ref}$ is the largest
    power across both panels in the displayed window. In each panel the
    dashed line is the $0.266$ THz bulk isofrequency contour of the corresponding
    branch from Eq.~\eqref{eq:disp_bulk}. The open circle marks the common
    theoretical wave vector $(2.582,-2.582)\,\mathrm{nm}^{-1}$ from
    Fig.~\ref{fig:splitting}(c).}
    \label{fig:266polarization}
\end{figure*}

For the right-handed incident mode and the populated right-handed bound mode used in Fig.~\ref{fig:splitting}, the two candidate splitting terms are
\[
\begin{aligned}
 i_R\to b_R+o_L &\qquad
   \Gamma_{i_R;\,o_L b_R}^{*}\,d_{o_L}^{\dagger}d_{b_R}^{\dagger}d_{i_R},\\
 i_R\to b_R+o_R &\qquad
   \Gamma_{i_R;\,o_R b_R}^{*}\,d_{o_R}^{\dagger}d_{b_R}^{\dagger}d_{i_R}.
\end{aligned}
\]
Both terms add one quantum to the occupied bound mode. The local cubic density shows why either outgoing polarization can enter. For illustration, set $z_\pm=u_A\pm iv_A$. Then $\mathcal G=(z_-^2z_+'+z_+^2z_-')/2$ and $u_A\rho_A=(z_-^2z_++z_+^2z_-)/2$. In the locally circular limit take $R=(1,i)$ and $L=(1,-i)$ in the common layer-$A$ frame with time dependence $e^{-i\omega t}$. For $i_R\to b_R+o_L$, the incident $i_R$ and the conjugated $o_L$ supply two $z_-$ components and the conjugated $b_R$ supplies $z_+$. For $i_R\to b_R+o_R$, both created modes supply $z_+$ and the incident mode supplies $z_-$. Both products occur in the density. Each branch has its own full layer sum and spatial integral in Eq.~\eqref{app:modevertex}, and a particular overlap can still cancel. In Fig.~\ref{fig:splitting}(d) the two allowed outputs are distinguished by their wave vectors and layer weights. At the crossing, the polarization measurement in Appendix~\hyperref[sec:app-D]{D} can distinguish them at the same wave vector.

These chirality labels refer to precession about the local ordered axis, which reverses between domains and rotates within the wall. The isolated Hamiltonian~\eqref{eq:hamiltonian} is invariant under simultaneous rotation of all spins about the laboratory $x$ axis and conserves $S^x_{\rm tot}=\sum_{\ell,j}S^x_{\ell j}$. The wave can exchange axial spin with the wall~\cite{ref54,ref55}, and the external drives and damping can also exert torques in the simulations. Conservation of total axial spin is therefore compatible with either outgoing mode chirality.

For a quantitative coupling in the unequal-stiffness bilayer the expansion point matters. The collinear reference used in Eq.~\eqref{app:vertexhp} has a nonzero first variation when $A_2\ne0$, as shown in Appendix~\hyperref[sec:app-A]{A}. A cubic correction to the local spin coordinates can then contribute through the linear energy. On the stationary canted wall, use the equilibrium layer angles $\Theta_\ell(x)$ and transverse components $(U_\ell,V_\ell)$ along $\partial_{\Theta_\ell}\mathbf m_\ell^{(0)}$ and $\mathbf m_\ell^{(0)}\times\partial_{\Theta_\ell}\mathbf m_\ell^{(0)}$, respectively. For $\varrho_\ell=U_\ell^2+V_\ell^2$, the density to use in the same mode projection is
\begin{align}
 \mathcal E_3^{\rm eq}={}&S^2\sum_\ell\bigg[
 \kappa_\ell\Theta_\ell'\mathcal G(U_\ell,V_\ell)
 \notag\\
 &\qquad-\frac{K}{a^2}\sin\Theta_\ell\cos\Theta_\ell\,
                            U_\ell\varrho_\ell\bigg]\notag\\
 &+\frac{J_0S^2}{2a^2}\sin(\Theta_A-\Theta_B)
             (U_A\varrho_B-U_B\varrho_A).
 \label{app:cantedvertex}
\end{align}
The last term comes from interlayer exchange between the tilted spins. For $\Theta_A=\theta$, $\Theta_B=\theta+\pi$ one has $U_B=-u_B$, $V_B=v_B$ and recovers Eq.~\eqref{app:cubicdensity}. At equilibrium the first variation vanishes. Equation~\eqref{app:modevertex} can then be evaluated using this density and the eigenmodes of that same wall. This evaluation requires the scattering states and the bound mode of the canted wall on the lattice and is not carried out in this work. Appendix~\hyperref[sec:app-D]{D} shows how to resolve the two transmitted polarizations in the simulated magnetization.

\section{Resolving chirality in reciprocal and real space}\label{sec:app-D}

Figure~\ref{fig:splitting}(e) shows one spatial peak where the two bulk branches have the same theoretical wave vector. Their opposite senses of precession can still be distinguished by the relative phase of the transverse components of the staggered magnetization. We use this relative phase to resolve the two polarizations at $0.266$ THz [Fig.~\ref{fig:266polarization}] and to trace the paths of the two beams at $0.310$ THz [Fig.~\ref{fig:beams}].

\textit{Wave-vector spectra at $0.266$ THz.} We recorded the transverse magnetization of both layers in the $500\times500$-cell region outlined in Fig.~\ref{fig:sidebands}(a), with the
drives set to $f_i=0.356$ THz and $f_b=0.090$ THz as in Fig.~\ref{fig:splitting}(e). After the initial $1$ ns of simulation,
we recorded $2$ ns at intervals of $0.2$ ps. For the spectra in
Fig.~\ref{fig:266polarization} we used the final $1$ ns (simulation
time $2\leq t<3$ ns), giving $5000$ samples and a Fourier frequency
spacing of $1$ GHz.

For each transverse component $j=y,z$ we formed the staggered
magnetization fluctuation
$\delta n_j=(\delta m_{{\rm top},j}-\delta m_{{\rm bottom},j})/2$.
We retained the relative phase of these components by evaluating
their complex Fourier amplitudes at $f=f_i-f_b=0.266$ THz,
\begin{equation}
\begin{aligned}
 \widetilde n_j(\mathbf k,f)
   &=2\sum_{\mathbf r} w_x(x)w_y(y)e^{-i\mathbf k\cdot\mathbf r}\\
   &\qquad\times\sum_t w_t(t)\,\delta n_j(\mathbf r,t)e^{2\pi i f t}.
\end{aligned}
\label{app:polarizationfft}
\end{equation}
Each Hann window $w_x,w_y,w_t$ is normalized to unit sum along its
axis. The factor of two gives the positive-frequency amplitude of a
real signal. In the transmitted domain the equilibrium N\'eel vector
points along $-\hat{\mathbf x}$. Taking $\mathbf e_1=\hat{\mathbf y}$
and $\mathbf e_2=-\hat{\mathbf z}$ in the convention of
Eq.~\eqref{eq:dynamics_matrix} gives the two projected spectral powers
\begin{equation}
 P_R=\tfrac12|\widetilde n_y+i\widetilde n_z|^2,\qquad
 P_L=\tfrac12|\widetilde n_y-i\widetilde n_z|^2 .
 \label{app:polarizationpower}
\end{equation}
For an ideally right-handed wave in this domain, $\widetilde n_z=-i\widetilde n_y$, so the two amplitudes add in $P_R$ and cancel in $P_L$. For the opposite sense of precession, $\widetilde n_z=+i\widetilde n_y$ and the roles reverse. This phase sensitivity distinguishes the two polarizations at the common wave vector.

The grid spacing is $2\pi/(500a)=0.0432\,\mathrm{nm}^{-1}$. At the
pixel nearest the theoretical crossing,
$(2.591,-2.591)\,\mathrm{nm}^{-1}$, the ratio $P_L/P_R$ is
approximately $10^{-7}$, i.e., $-70$ dB. This pixel is one grid step in $k_y$ from the peak marked in Fig.~\ref{fig:splitting}(e). The weak left-handed ridge follows the
shallow left-handed isofrequency contour through the crossing, while
the right-handed ridge follows the steep right-handed contour. Since
$\mathbf v_{g,\sigma}=\nabla_{\mathbf k}\omega_\sigma$ is normal to
each contour, these orientations are consistent with a transmitted
group velocity directed mainly across the wall for the right-handed
branch and mainly along the wall for the left-handed branch. At the common wave vector $(q_{\rm ref},-q_{\rm ref})$, Eq.~\eqref{eq:disp_bulk} gives approximately $(578,-110)$ m/s for the right-handed and $(110,-578)$ m/s for the left-handed wave, i.e., $11^\circ$ and $79^\circ$ from the wall normal.
Thus the two polarization maps resolve contributions to the peak in Fig.~\ref{fig:splitting}(e) even where the branch wave vectors coincide. The right-handed contribution dominates near the crossing. The single-pixel ratio quoted above compares a sharp right-handed peak with a left-handed ridge that is spread along a nearly flat contour. Moreover, because the left-handed wave propagates mainly along the wall, only part of it may cross the detection window. The ratio should therefore not be read as the branching ratio of the two channels.

\textit{Real-space beams at $0.310$ THz.} For Fig.~\ref{fig:beams}, we turn on the bound-wave drive at $t=0$ and the incident drive at $1.8$ ns. To follow both beams across the transmitted domain, we use a $352\times600$-cell window extending from the wall at $x=0$, with $y=0$ at the sample center. At each cell we fit $\delta n_y$ and $\delta n_z$ to a sum of harmonics using Hann weights at the $5000$ sample times in $2\leq t<3$ ns.

Let $N_j(x,y)$ denote the fitted complex amplitude at $0.310$ THz for the time dependence $e^{-2\pi i f_s t}$. Following Eq.~\eqref{app:polarizationpower}, we form $\mathcal A_{R,L}=(N_y\pm iN_z)/\sqrt{2}$, with the upper sign for $R$. For each polarization $\lambda=R,L$, the reconstructed spectral power is
\begin{equation}
 P_\lambda(x,y)=
 \left|\mathcal F_y^{-1}\!\left[
 M_-(k_y)\,\mathcal F_y[\mathcal A_\lambda]
 \right](x,y)\right|^2 .
 \label{app:realpower}
\end{equation}
Here $\mathcal F_y$ denotes the discrete Fourier transform along $y$ and $M_-(k_y)$ equals one for $k_y<0$ and zero otherwise. We thus select the sign of the along-wall wave number in the complex field and take the squared modulus only after transforming back to real space. The two maps in Fig.~\ref{fig:beams} are normalized separately to show the beam paths. This leaves the centroids unchanged but removes information about the relative powers of the two beams.

To avoid fitting a nearly vertical line, we use the dominant propagation axis of each beam as the independent variable. For the right-handed beam we fit the power-weighted mean of $y$ as a linear function of $x$ over $15\leq x\leq85$ nm. For the nearly wall-parallel left-handed beam we fit the power-weighted mean of $x$ as a linear function of $y$ over $-75\leq y\leq10$ nm. We exclude $x<4$ nm from the latter average to reduce the contribution from the wall. The fitting intervals avoid the outer edges of the detection window.

Extrapolating the fits to $x=0$ gives $y=43.25$ nm for the right-handed beam and $43.09$ nm for the left-handed beam, both close to the incident drive center $y_0=43.65$ nm. The fitted angular separation is $67.64^\circ$ for the full record. Repeating the analysis for the first and second halves of the record gives angular separations of $67.31^\circ$ and $67.24^\circ$, respectively. These values differ from that of the full record by up to $0.4^\circ$, which we take as the uncertainty of the separation.

\end{document}